\documentclass[conference]{IEEEtran}
\IEEEoverridecommandlockouts
\usepackage{amsmath,amssymb,amsfonts}
\usepackage{graphicx}
\usepackage{textcomp}
\usepackage{xcolor}
\usepackage[hidelinks]{hyperref}
\usepackage{times}
\newcommand{\papertitlefont}{\rmfamily}
\usepackage{array}
\renewcommand{\figurename}{Figure}

\begin{document}

\title{{\papertitlefont\fontsize{16pt}{19.2pt}\selectfont\bfseries
Difference-Guided Gating Method for High-Fidelity Fetal Heart Ultrasound Object Detection}}

\author{%
\IEEEauthorblockN{%
  {\papertitlefont\fontsize{11bp}{13.2bp}\selectfont
   Wenda Qi, MingYam Yeung, Federica Fontanella,}
  {\papertitlefont\fontsize{11bp}{13.2bp}\selectfont
   Camilla Fazi, and
   Netzahualcoyotl Hernandez-Cruz\textsuperscript{*}}%
}%
\thanks{%
This work was supported by the Research Development Fund
Grant No. RDF-25-01-076.
}%

\thanks{%
Wenda Qi, MingYam Yeung, and Netzahualcoyotl Hernandez-Cruz
are with the Academy of Artificial Intelligence and
Advanced Technology, Xi'an Jiaotong-Liverpool University,
Suzhou, 215400, China
(e-mails: \protect\nolinkurl{wenda.qi@student.xjtlu.edu.cn};
\protect\nolinkurl{mingyam.yeung@student.xjtlu.edu.cn};
\protect\nolinkurl{n.hernandezcruz@xjtlu.edu.cn}).
}%
\thanks{%
Federica Fontanella is with the Department of Obstetrics
and Gynecology, University Medical Center Groningen,
9713GZ, Groningen, Netherlands
(e-mail: \protect\nolinkurl{f.fontanella@umcg.nl}).
}%
\thanks{%
Camilla Fazi is with the Department of Neurosciences,
Psychology, Drug Research and Child Health,
University of Florence, 50139, Florence, Italy,
and the Division of Neonatology,
Careggi University Hospital of Florence,
50134, Florence, Italy
(e-mail: \protect\nolinkurl{camilla.fazi@unifi.it}).
}%
\thanks{%
*Corresponding author: Netzahualcoyotl Hernandez-Cruz.
}%
}
\IEEEaftertitletext{\vspace{-30pt}}

\maketitle
\begin{abstract}

In fetal echocardiography, cardiac anatomical structures exhibit unique, subtle morphological features that are challenging to detect. To address this issue, we developed DGM (Difference-Guided Method), a YOLOv8-based detection framework that, together with the Adaptive Spatial Feature Fusion (ASFF) module, is used for detecting fetal cardiac anatomical structures. The DGM consists of two components: first, a difference-aware mechanism that captures fusion-induced feature degradation; second, a learnable gate that adaptively recovers lost details in the original features. Specifically, we design a difference-aware mechanism that captures and quantifies the degradation introduced during fusion by comparing the original and fused features at each layer. Guided by this difference-aware signal, a learnable gate dynamically reweights the original features, adaptively restoring details lost during fusion and mitigating information degradation in noisy fetal cardiac images. Experiments were conducted on a dataset comprising $300$ images, divided into training, validation, and test sets of $200$, $50$, and $50$ images, respectively. DGM achieved an $AP_{50}$ of $0.8286$, representing a $3.09\%$ relative improvement over the baseline. These results show that DGM reduces detail loss during multi-scale fusion and improves detection accuracy for anatomical structures in fetal cardiac imaging. The code is available at \textcolor{blue}{\url{https://github.com/wenda-qi24/DGM-YOLOv8}}
\end{abstract}
\vspace{6pt}

\setlength{\parskip}{3bp}

\begin{figure*}[t!]
    \centering
    \includegraphics[width=\linewidth]{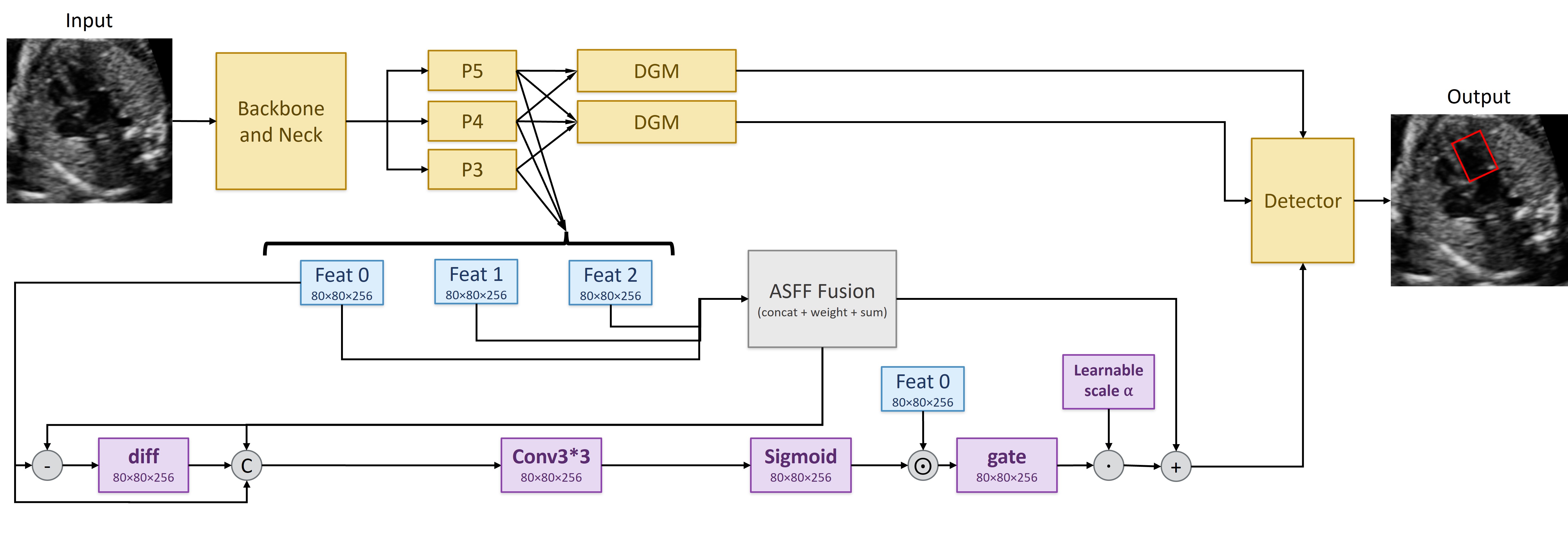}
    \caption{Overview of the Difference-Guided Method (DGM), where the yellow blocks denote the baseline (YOLOv8), the blue blocks represent the ASFF process, and the purple blocks indicate the proposed DGM components. In DGM multi-scale backbone/neck features are fused via ASFF, then compared with the identity feature to compute a difference feature. The fused, identity, and difference features are concatenated and passed through a learnable gate, whose output is added back to the fused feature (scaled by $\alpha$) to produce the refined representation for detection.}
    \label{fig:dgm_structure}
\end{figure*}

\section{Introduction}
Fetal echocardiography is a primary ultrasound screening modality in prenatal care, requiring extensive operator expertise to detect subtle cardiac anomalies \cite{DAlberti2025,Pateye101263}. However, a severe shortage of sonographers creates a need for computer-aided tools to support clinical workflows \cite{kumar2025}.

In fetal cardiac image object detection, the main challenges include speckle noise, acoustic shadowing and signal dropout, together with substantial scale variation and view-dependent anatomical appearance. These factors can obscure anatomical features and compromise boundary delineation, thereby reducing detection accuracy \cite{prenatal_outcome}. For instance, the four‑chamber view occupies a considerable proportion of image pixels, whereas smaller structures, including the moderator band, atrial septum, and valvular attachments, cover a limited pixel area \cite{Li2026}. Research on YOLO techniques has shown promising results due to their efficiency and real‑time performance \cite{kotthapalli2025}. Nevertheless, standard feature fusion within the neck module may cause the loss of original spatial information, thereby degrading its performance on fetal cardiac object detection. To address these issues, adaptive spatial feature fusion (ASFF) \cite{asff} and other spatial fusion strategies have been widely used in this field.

ASFF adopts a simple weighted fusion strategy and cannot retain original features. This strategy implicitly assumes that fused features outperform original features, an assumption that may not hold under the aforementioned challenges. When testing ASFF on fetal cardia images, experiments confirm that ASFF alone causes a performance collapse on the moderator band and clear drops on the atrial septum and foramen ovale.

To address this problem, we developed DGM, a Difference-Guided Gating method for high-fidelity fetal heart ultrasound object detection. Our contributions are:
\begin{itemize}
\item A difference-aware mechanism to capture fusion-induced feature degradation. The mechanism computes the discrepancy between the original and fused features, pinpointing information loss during fusion.
\item A learnable gate to recover lost details from the original features adaptively. It applies spatial channel responses to suppress noise while enhancing informative signals.
\end{itemize}

\section{Related Work}
Recent developments in the YOLO series \cite{yolo} have demonstrated the effectiveness in object detection tasks. YOLOv8 \cite{YOLOv8} adopts a decoupled detection head and anchor‑free paradigm, which can improve generalization and localization accuracy. YOLO11 \cite{yolo11,10.1007/978-3-031-94562-5_20} introduces C3K2 and C2PSA modules to enhance feature representation and attention. The latest YOLOv26 \cite{yolo26} completely removes the Distribution‑Focal Loss (DFL) \cite{dfl} and adopts the Small‑Target‑Aware Label Assignment (STAL) to ensure supervision for small objects. These improvements share a common objective: preserving and enhancing small‑object features. In addition, modified variants such as YOLO‑PICO \cite{yolo-pico} are being used for the extraction of information in tiny objects, and YOLO‑CBAM \cite{yolo-cbam} for the improvement of attention toward small objects under complex backgrounds, which further suggest that feature preservation and extraction play a role in this task. %

The above methods adopt the PAN-FPN cross-scale fusion paradigm, where multi-scale features are concatenation without scale awareness. This aggregation mechanism may trigger fusion‑induced feature degradation, which motivates our expectation that optimizing the feature fusion strategy upon the YOLO could yield improved detection performance.

For improving YOLO’s fixed fusion design, adaptive feature fusion is a common direction. BiFPN \cite{bifpn} reconstructs the neck architecture and performs spatial fusion with global scalar weights. By contrast, ASFF achieves fusion through pixel-wise spatial adaptive weighting. Both approaches implement adaptive feature fusion. YOLOv8 architecture exhibits competitive feature extraction performance, so the modular‑designed ASFF can serve as a feasible optimization solution. Nevertheless, BiFPN and ASFF share the common limitation that original features are lost after spatial fusion. In addition, their difference‑aware perception is passive and subject to disconnection between channel and spatial information. The concept of gating can be observed in architectural designs, but a dedicated gating mechanism is absent.

Motivated by these observations, we hypothesize that a difference‑aware mechanism, equipped with learnable gates and fused feature maps, can improve object detection through selectively restoring original feature representations.

\section{Methodology}

To test our hypothesis, we developed DGM, which extends the ASFF module in YOLOv8. Following the standard ASFF operations of feature alignment, channel compression, and multi-scale weighted fusion, an initial fused feature is obtained; as shown in Fig.~\ref{fig:dgm_structure}, we calculate the element-wise difference between the fused feature and the original feature at the corresponding level to characterize feature changes induced by multi-scale fusion. The fused, original, and difference features are concatenated to form a difference-aware representation, which is then fed into a lightweight convolutional gating network. The gating network generates soft, channel-wise spatial gating maps that adaptively regulate the contribution of the original feature at each spatial location and channel. A learnable scaling parameter further controls the overall strength of this feature refinement process, allowing the network to progressively determine whether and to what extent the original feature should be retained. The final output is obtained by adaptively combining the fused and original features, thereby preserving potentially weakened local anatomical information while retaining the complementary semantic context provided by multi-scale fusion.

\subsection{Difference-aware Mechanism}
In the original ASFF, features from three different scales are first aligned to the same spatial resolution and channel dimension. A lightweight convolutional subnetwork then produces three spatial weight maps \(w_0, w_1, w_2\), normalized by a softmax operation so that \(w_0 + w_1 + w_2 = 1\) at each spatial location. The initial fused feature is computed as
\begin{equation}
F_{\text{fused}} = w_0 \cdot F_0 + w_1 \cdot F_1 + w_2 \cdot F_2
\label{eq:fused_feature}
\end{equation}

where $F_i$ denotes the feature from the $i-th$ scale after spatial alignment and channel compression.

Although ASFF adaptively combines multi-scale features, it does not explicitly measure how much the fused feature differs from the original feature at the current level. Without this information, it is difficult for the network to determine whether the fusion preserves useful local information or weakens it. This issue is particularly important in fetal cardiac ultrasound images, where speckle noise, blurred boundaries, and small structures can make cross-scale feature fusion more sensitive to misalignment. For example, features from other scales may introduce noise or weaken useful details during fusion. In such cases, the network should be able to recognize these changes and retain more information from the original feature when necessary. Fusion is needed because fetal cardiac structures vary greatly in scale. Large structures need global context, while small structures need fine spatial details.A single scale cannot capture both; multi-scale fusion gives more complete detection information. Since fusion may change the current-scale feature, we compute their difference to measure this change.

\begin{figure}[htbp]
    \centering
    \includegraphics[width=1.1\linewidth, trim={3.5cm 0 0 0}, clip]{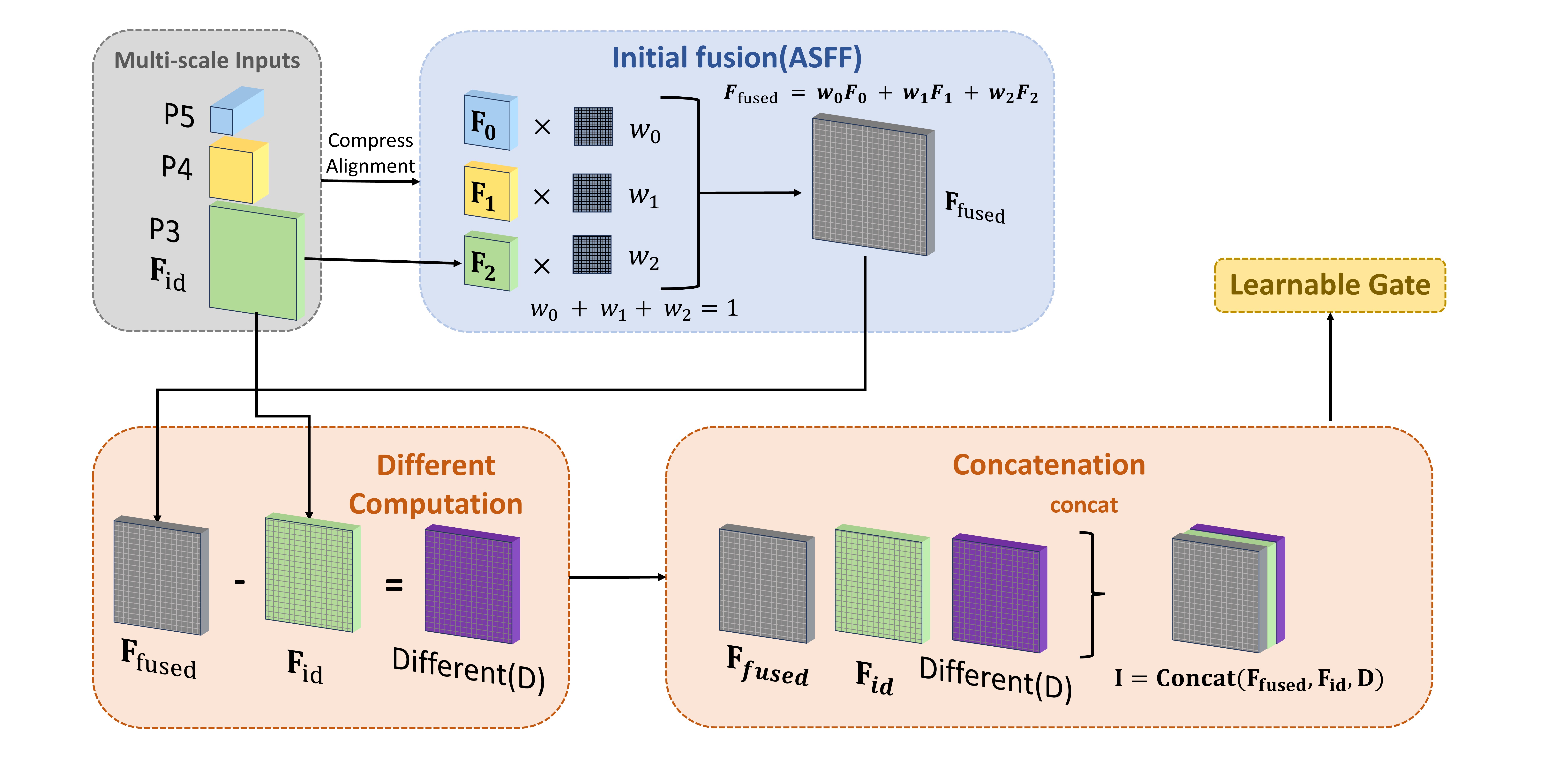}
    \caption{Proposed difference-aware mechanism in DGM. Multi-scale features \(P3\), \(P4\), and \(P5\) are first compressed and aligned to the same spatial resolution and channel dimension; where \(P3 = F_{\mathrm{id}}\). The aligned multi-scale features are then fused through ASFF to generate the fused feature \(F_{\mathrm{fused}}\). The difference feature \(D\) is obtained by computing the discrepancy between \(F_{\mathrm{fused}}\) and the identity feature \(F_{\mathrm{id}}\). Finally, \(F_{\mathrm{fused}}\), \(F_{\mathrm{id}}\), and \(D\) are concatenated to form the difference-aware representation, which is further fed into the learnable gate for adaptive refinement.}

    \label{fig:dgm_structure2}
\end{figure}

As shown in Fig.~\ref{fig:dgm_structure2}, we explicitly compute the element-wise difference between the fused feature and the identity feature \(F_{\text{id}}\), i.e., the feature of the current scale before multi-scale fusion:
\begin{equation}
D = F_{\text{fused}} - F_{\text{id}}.
\label{eq:diff_d}
\end{equation}
Here, $F_{id}$ is the feature of the current scale before multi-scale fusion, and $F_{fused}$ is the fused feature obtained by combining aligned features from different scales. 

The difference tensor $D$ has the same spatial and channel dimensions as $F_{fused}$ and $F_{id}$. Each entry indicates, at a specific spatial location and channel, how much the fusion has increased or decreased the feature response relative to the identity feature. The sign of $D$ preserves the direction of fusion-induced changes, which absolute difference discards. This cue helps the gate adapt the contribution of $F_{id}$ when fusion amplifies noise or weakens small-structure details.

We use \(D\) as an explicit difference-aware signal rather than as a direct residual correction. Specifically, \(D\) is concatenated with \(F_{\text{fused}}\) and \(F_{\text{id}}\) and fed into the subsequent gating module. This design allows the gate to observe both the fused representation and its change from the original feature, enabling it to learn when and where the original feature should contribute more. For example, when the fused feature contains noisy or less reliable information, the gate can increase the contribution of the identity feature, while reliable fusion results can be retained. This adaptivity is particularly important for small anatomical structures, where limited spatial support makes cross-scale feature fusion more sensitive to misalignment and information weakening.

\subsection{Learnable Gate}
The gating module is a lightweight convolutional subnetwork that produces a soft gating map \(G\) to adaptively regulate the contribution of the identity feature to the fused representation. The module takes three tensors as input: the fused feature \(F_{\text{fused}}\), the identity feature \(F_{\text{id}}\), and their difference \(D\). These tensors are concatenated along the channel dimension:

\begin{equation}
I=\operatorname{Concat}\left(F_{\text{fused}},F_{\text{id}},D\right)
\label{eq:concat_input_I}
\end{equation}

Where $D=F_{\text{fused}}-F_{\text{id}}$. If each feature contains \(C\) channels, the resulting representation \(I\) contains \(3C\) channels. Concatenation provides complementary cues: $F_{fused}$ is the base, $F_{id}$ provides candidate details, and $D$ indicates how fusion changed the response. The explicit difference signal is $D$, which lets the gate decide where and to what extent $F_{id}$ should contribute.%

The gating network consists of a single \(3\times3\) convolution with padding 1, which maps the \(3C\)-channel input to \(C\) channels. No batch normalization is applied after this convolution. We intentionally omit normalization because the input already contains an explicit difference signal, and additional normalization may dampen the magnitude information that is useful for the gate. The output is passed through a sigmoid function:
\begin{equation}
G=\sigma\left(\operatorname{Conv}_{3\times3}(I)\right)
\label{eq:gate_map}
\end{equation}
Where \(G\in[0,1]^{C\times H\times W}\) provides spatially and channel-wise adaptive gating responses. Since the sigmoid function produces continuous values in the range \([0,1]\), the gate provides soft rather than binary control over the contribution of the identity feature.

The convolution weights are initialized using Kaiming normal initialization. To control the initial gating response at different feature levels, the convolution bias is initialized to \(-6.0\), \(-3.0\), and \(0.0\) for levels 0, 1, and 2, respectively. After the sigmoid activation, these values correspond to initial gate responses of approximately \(0.0025\), \(0.0474\), and \(0.5\), respectively. This hierarchical initialization keeps the gate conservative at high-resolution levels while allowing a moderate initial response at the lowest-resolution level.

In addition, a learnable scalar parameter \(\alpha\) is introduced to control the overall strength of the identity-feature refinement. It is initialized to zero:
\begin{equation}
\alpha=0.
\label{eq:alpha}
\end{equation}
Therefore, the identity-refinement branch is initially inactive, and the module starts from the original ASFF output. During training, \(\alpha\) is jointly optimized with the other network parameters to adaptively control the contribution of the identity feature.

In the residual-add mode used in our implementation, the final output is computed as
\begin{equation}
F_{\text{out}}
=
F_{\text{fused}}
+
\alpha G\odot F_{\text{id}}
\label{eq:gated_residual}
\end{equation}
Where $\odot$ denotes element-wise multiplication. The fused feature is retained as the base representation, while the gated identity feature provides an adaptive residual contribution. The fused feature is retained as the base representation to avoid overriding reliable multi-scale semantics, while the gated identity feature provides an adaptive residual contribution.
{} If the fused feature is more useful, backpropagation can push $G$ toward zero, so $F_{out}$ remains close to $F_{fused}$; $D$ only provides a cue, and the gate learns whether to use it.
The learnable scalar $\alpha$ controls the overall strength of this contribution, whereas $G$ determines its spatial and channel-wise distribution.

This formulation allows the module to preserve the original ASFF representation while selectively introducing information from the current feature level. When the gating response is small, the output remains close to the fused feature. When the gating response becomes stronger during training, more information from the identity feature is introduced. Thus, the gating mechanism does not replace the multi-scale fusion process; instead, it adaptively complements the fused representation with information from the original feature.

\section{Experiments}
\subsection{Dataset}
We utilized FOCUS~\cite{songxiong2025focus}, consisting of $300$ four-chamber-view ultrasound images of normal fetuses from $217$ pregnant participants aged over $18$ years during the second trimester. No new data were collected. We used the training/validation/test partition as released with the dataset corresponding to $200$, $50$, and $50$ images, which the original publication reports was performed at the participant level.

The images are provided as PNG files with resolutions ranging from $640 \times 392$ to $1137 \times 787$ pixels (mean: $956 \times 655$, SD: $88 \times 74$) and include the original segmentation masks for the thorax and heart. To support our study's objectives, we enriched the dataset with bounding boxes for $14$ anatomical structures and the heart as a whole (HEART): atrioventricular valves offset (AVO), cardiac apex (Apex), descending aorta (DA), foramen ovale (FO), interatrial septum (IAS), interventricular septum (IVS), left atrium (LA), left ventricle (LV), mitral valve (MV), moderator band (MB), right atrium (RA), right ventricle (RV), tricuspid valve (TV), and spine, together with corresponding textual descriptions for each structure. The annotations were provided by an experienced fetal ultrasound gynecologist and a pediatrician specializing in cardiology.%

\subsection{Implementation Details}
The proposed DGM was implemented based on YOLOv8. The YOLOv8 architecture was used as the baseline, and all models were trained from scratch without pretrained weights. The models were trained for $100$ epochs with an input image size of \(640\times640\), using one NVIDIA RTX $4090$ GPU for each training run. The experiments were conducted using Python $3.11.11$ and CUDA $11.8.0$.

The DGM was embedded into the three ASFF blocks of the YOLOv8 neck, corresponding to the P3/8, P4/16, and P5/32 feature levels. The same ASFF configuration and network connections were used for both the ASFF baseline and DGM to ensure a fair comparison. To evaluate the stability and reproducibility of the results, ten independent training runs were conducted using ten random seeds.

\section{Results and Discussion}
\subsection{Ablation Study}
As shown in Table~\ref{tab:ablation1}, introducing ASFF provides a slight improvement over the baseline, while further integrating DGM achieves a significant performance gain. This indicates that the proposed difference-guided refinement mechanism effectively enhances feature fusion beyond conventional adaptive fusion.
\begin{table}[htbp]
    \centering
    \caption{Ablation study on DGM. Standard deviation over ten random seeds. The plus sign indicates adding the corresponding component to the baseline. DGM extends ASFF; ``w/o gate'' and ``w/o diff'' are ablations of its two added components. }
    \label{tab:ablation1}
    \begin{tabular}{lccc}
        \hline
        \textbf{Method} & \textbf{mAP} & \textbf{Improvement}\\
        \hline
        Baseline             & $79.77$ $\pm$ $1.84$ & $-$ \\
        \quad + ASFF        & $80.30$ $\pm$ $1.24$ & $+0.53$ \\
        \quad + DGM  & \textbf{$82.86$ $\pm$ $1.19$} & \textbf{$+3.09$} \\
        \quad w/o gate      & $81.55$ $\pm$ $1.46$ & $+1.78$ \\
        \quad w/o diff      & $81.72$ $\pm$ $1.65$ & $+1.95$ \\

        \hline
    \end{tabular}
\end{table}

The results demonstrate that the improvement mainly comes from the additional refinement process introduced by DGM, rather than adaptive fusion alone. DGM achieves a precision of $79.92\%$ with $81.60$ false detections, compared with $78.29\%$ precision and $88.91$ false detections for the baseline.

\subsection{Comparison with State‑of‑the‑Art}
We compared DGM against five object detection methods, including YOLOv8 (our baseline), YOLO11, YOLO26, and two YOLOv8-based variants incorporating ASFF and CBAM. All models were trained under the same settings, and the mean average precision at IoU threshold $0.5$ ($AP_{50}$) is reported. As shown in Table~\ref{tab:sota_comparison}, DGM achieves the best results, outperforming the baseline by $+3.09$ $AP_{50}$.
\begin{table}[htbp]
    \centering
    \caption{Comparison of DGM with representative object detection methods on the FOCUS dataset. Results are reported as mean $\pm$ standard deviation over ten random seeds.}
    \label{tab:sota_comparison}
    \begin{tabular}{lccc}
        \hline
        \textbf{Method} & \textbf{$AP_{50}$} & \textbf{Gain/Loss over the baseline}\\
        \hline
        YOLOv8             & $79.77$ $\pm$ $1.84$ & $-$ \\
        YOLOv8 + ASFF       & $80.30$ $\pm$ $1.24$ & $+0.53$ \\
        YOLOv8 + CBAM       & $80.89$ $\pm$ $1.87$ & $+1.12$ \\
        YOLO11             & $78.44$ $\pm$ $1.24$ & $-1.33$ \\
        YOLO26             & $67.61$ $\pm$ $1.33$ & $-12.16$ \\
        YOLOv8 + DGM (Ours) & \textbf{$82.86$ $\pm$ $1.19$} & \textbf{$+3.09$} \\
        \hline
    \end{tabular}
\end{table}

The results in Table~\ref{tab:sota_comparison} demonstrate that integrating DGM into YOLOv8 provides a consistent improvement over the baseline, whereas the improvements obtained by ASFF ($+0.53$) and CBAM ($+1.12$) are relatively limited. Although YOLO11 and YOLO26 represent newer YOLO architectures, they do not achieve better performance than YOLOv8 on this dataset, indicating that general architectural improvements do not necessarily translate into improved detection of fetal cardiac anatomical structures. In contrast, the improvement achieved by DGM suggests that explicitly modeling fusion-induced feature changes and adaptively refining fused representations can better preserve discriminative information for this task.

Since fetal cardiac anatomical structures exhibit substantial variations in size and visual appearance, we further evaluate the performance of DGM on several challenging categories with small size or unclear boundaries. These categories include atrioventricular valves offset (AVO), cardiac apex (Apex), interatrial septum (IAS), and moderator band (MB). The results were obtained from ten random-seed experiments using the baseline YOLOv8 and DGM. Table~\ref{tab:difficult_categories} summarizes the detection
performance on these challenging anatomical structures.

\begin{table}[htbp]
    \centering
    \caption{Detection performance on challenging fetal cardiac anatomical structures. Standard deviation over ten random seeds.}
    \label{tab:difficult_categories}
    \begin{tabular}{lccc}
        \hline
        \textbf{Category} & \textbf{Baseline} & \textbf{DGM} & \textbf{Improvement} \\
           \hline
        AVO & $36.04$ $\pm$ $10.18$ & $41.72$ $\pm$ $6.25$ & $+5.68$ \\
        Apex & $58.60$ $\pm$ $10.97$ & $62.34$ $\pm$ $8.80$ & $+3.74$ \\
        IAS & $56.21$ $\pm$ $6.53$ & $62.82$ $\pm$ $8.65$ & $+6.61$ \\
        MB & $35.17$ $\pm$ $19.02$ & $46.44$ $\pm$ $12.68$ & $+11.27$ \\
        \hline
    \end{tabular}
\end{table}

As observed, DGM consistently improves $AP_{50}$ across all difficult categories, with the most significant gain on MB ($+11.27$), which is often hard to detect due to its thin and elongated shape. The improvements on AVO ($+5.68$), Apex ($+3.74$), and IAS ($+6.61$) further confirm the robustness of our method in handling challenging anatomical landmarks.

\subsection{Visualization Analysis}
We provide qualitative visualization results on representative fetal cardiac ultrasound images. Each example contains the original ultrasound image, the corresponding ground-truth annotations, and the detection results generated by the proposed method. %

\begin{figure}[htbp]
    \centering

    \includegraphics[width=\linewidth]{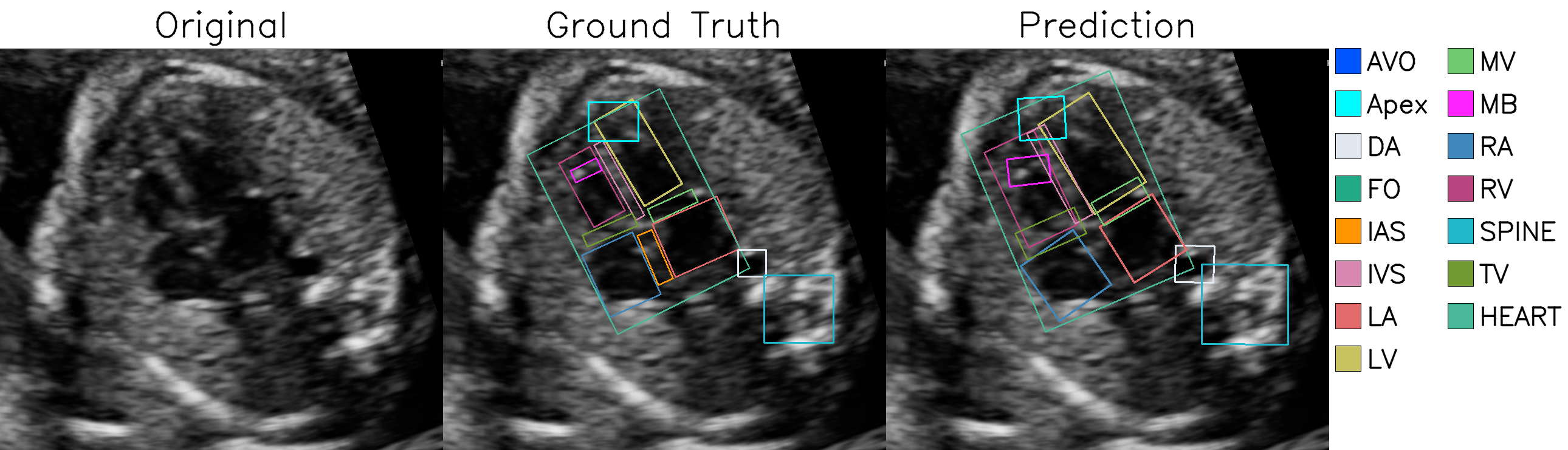}

    \caption{Qualitative results on representative successful detection cases on Patient $162$.}
    \label{fig:all_goodcase}
\end{figure}

As shown in Fig.~\ref{fig:all_goodcase}, DGM accurately localizes multiple cardiac anatomical structures with clear boundaries and stable predictions. The results demonstrate that the proposed module can effectively aggregate multi-scale information while preserving spatial details required for accurate localization.

\begin{figure}[htbp]
    \centering
    \includegraphics[width=\linewidth]{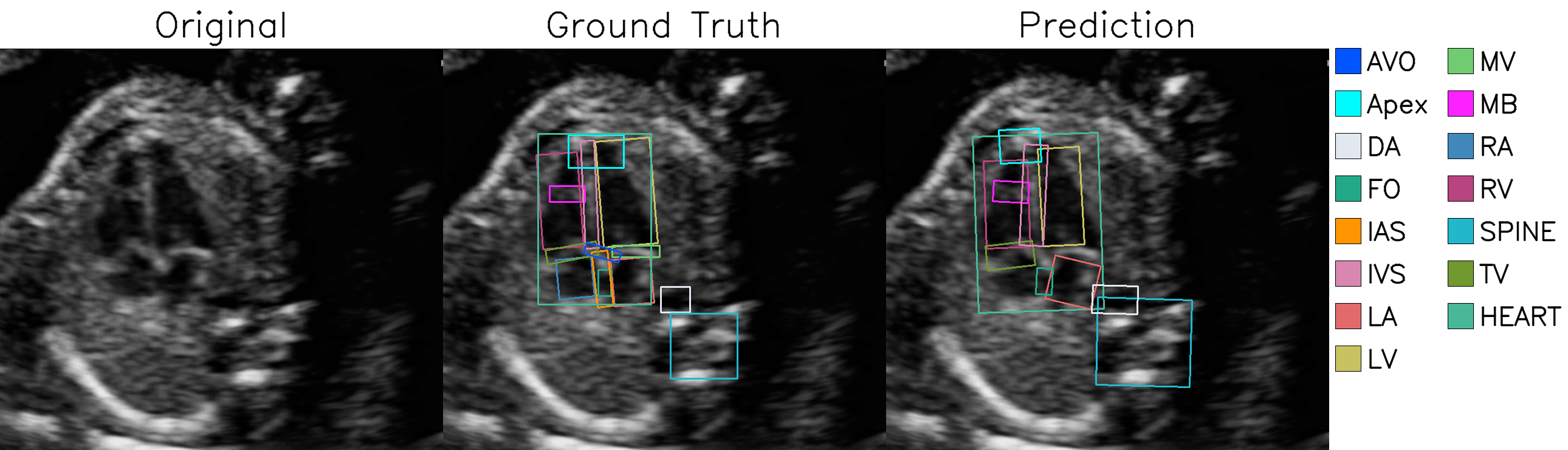}
    \caption{Qualitative results on challenging detection cases on Patient $266$.}
    \label{fig:all_challengecase}
\end{figure}

In more challenging cases (Fig.~\ref{fig:all_challengecase}), the ultrasound images contain stronger noise interference, blurred anatomical boundaries, or complex surrounding structures. Despite these difficulties, DGM maintains relatively stable detection results, indicating that the proposed difference-aware refinement mechanism helps the network better utilize complementary information from different feature scales.

\begin{figure}[htbp]
    \centering
    \includegraphics[width=\linewidth]{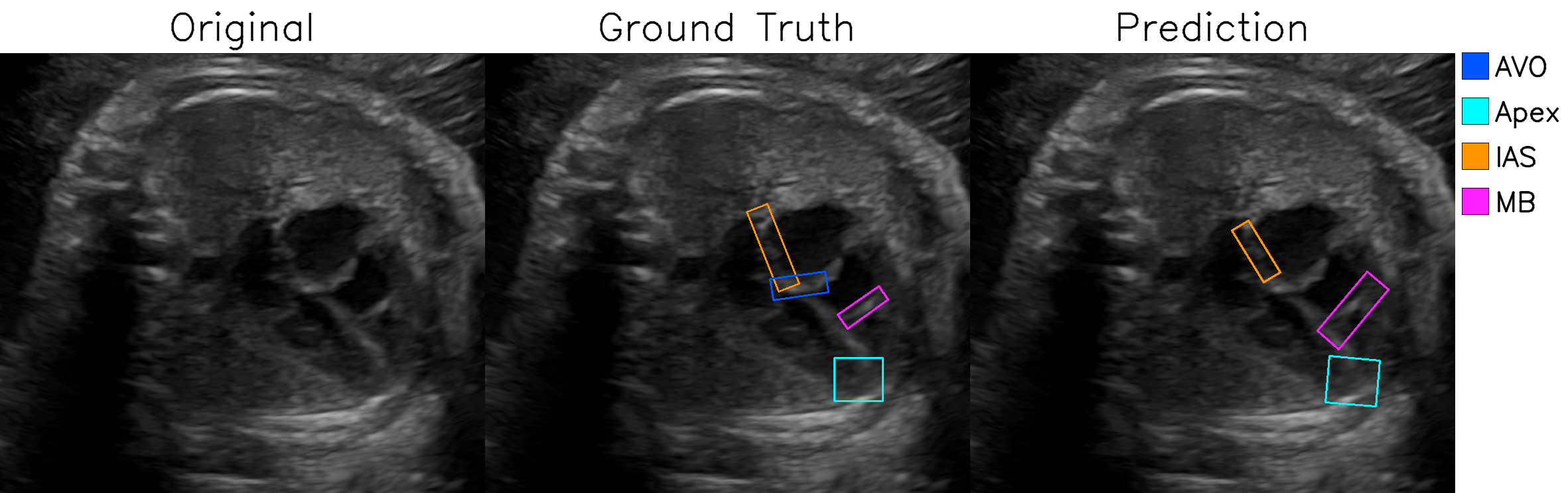}
    \caption{Successful detection results on difficult anatomical categories on Patient $037$.}
    \label{fig:difficult_goodcase}
\end{figure}

Since small and structurally complex anatomical structures are more sensitive to feature misalignment, we further visualize detection results for several difficult categories, including the atrioventricular valves offset, interatrial septum, and moderator band. As shown in Fig.~\ref{fig:difficult_goodcase}, DGM improves the localization of these challenging targets by maintaining more discriminative spatial information during feature fusion.

\begin{figure}[htbp]
    \centering
    \includegraphics[width=\linewidth]{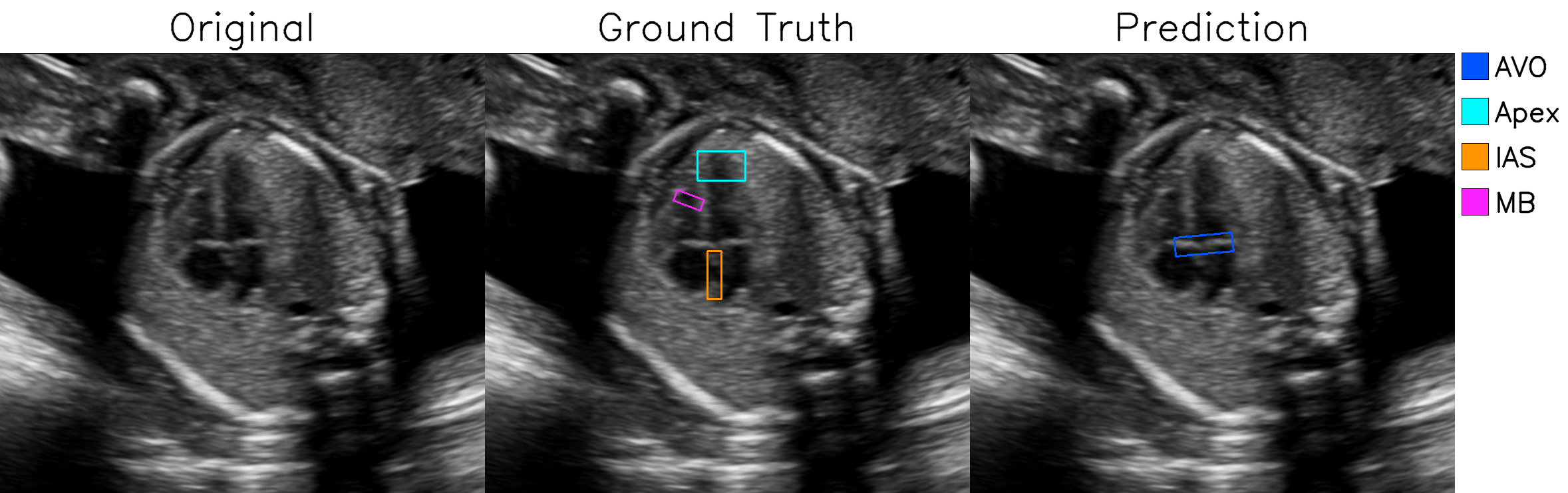}
    \caption{Failure cases on difficult anatomical categories on Patient $056$.}
    \label{fig:difficult_challengecase}
\end{figure}

However, some failure cases remain for extremely small or low-contrast structures (Fig.~\ref{fig:difficult_challengecase}). These errors mainly occur when anatomical boundaries are ambiguous or when the target occupies very limited spatial regions. Such cases highlight the inherent difficulty of fetal cardiac ultrasound detection and suggest that further improvements may require larger datasets and more diverse clinical samples.

\begin{figure}[htbp]
    \centering
    \scalebox{1}[0.80]{\includegraphics[width=1\linewidth]{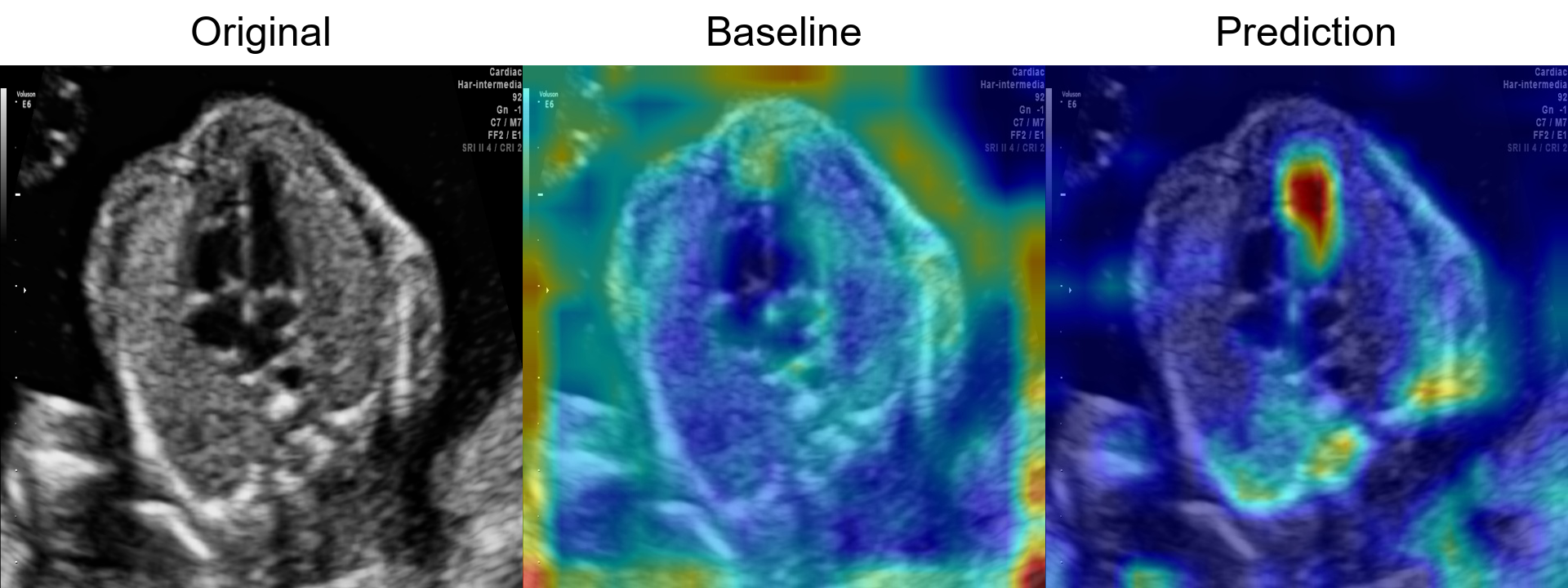}}\par
    \scalebox{1}[0.80]{\includegraphics[width=1\linewidth]{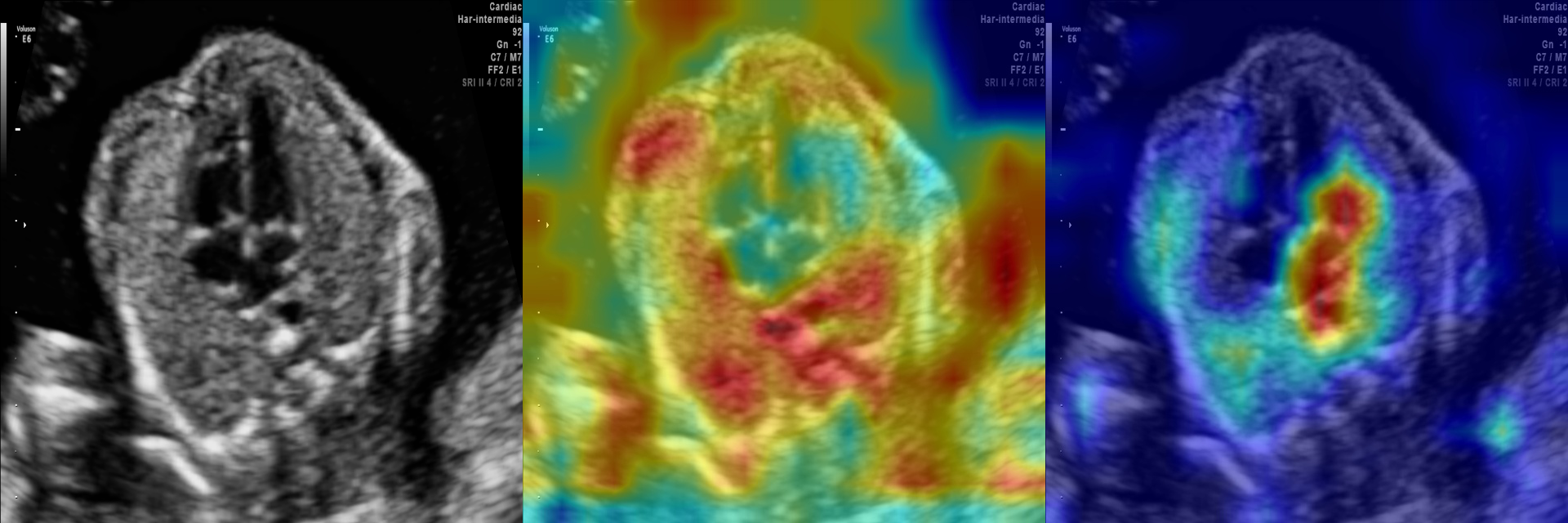}}
    \caption{Feature activation visualization of DGM. The triple set of images (original, baseline, and prediction) from Patient $002$ at the top and from Patient $011$ at the bottom. The top image corresponds to the classification of the left ventricle (LV), and the bottom image to the left atrium (LA). Warmer colors (red and yellow) denote stronger model activation, and cooler colors (blue) denote weaker activation. }
    \label{fig:heatmap}
\end{figure}

Finally, as shown in Fig.~\ref{fig:heatmap}, feature activation maps are visualized to analyze the effect of DGM on feature representation. Compared with the baseline, DGM produces more concentrated responses for the targeted bounding box of the left ventricle (LV) in the top image and left atrium (LA) in the bottom image, suggesting that the proposed module improves the ability of the network to capture informative spatial patterns. Which are consistent with the quantitative improvements reported in previous experiments.

\subsection{Limitations}

This study has two limitations. First, evaluation relies on a single, small dataset, limiting generalization to broader clinical scenarios. Second, while DGM reduces fusion-induced feature degradation in fetal cardiac ultrasound images, it may still struggle with extremely small, weak-boundary anatomical structures and severe imaging noise. Future work will expand the dataset and improve the framework's clinical adaptability.

\section{Conclusion}
In this paper, we addressed the challenge of detecting subtle anatomical structures in fetal cardiac ultrasound images, where speckle noise, blurred boundaries, and multi-scale variations often degrade detection performance. To mitigate fusion-induced feature degradation, we proposed DGM, a difference-guided gating method integrated into the ASFF module of a YOLOv8-based detector. DGM explicitly computes the discrepancy between fused and original features, and employs a learnable gate to restore informative details from the original feature representation adaptively.

Quantitative and qualitative results confirmed DGM effectively preserves local anatomical information during multi-scale fusion, leading to more accurate detection of small and structurally complex cardiac structures. %

\IEEEtriggeratref{18}
\bibliographystyle{IEEEtran}
\bibliography{references}

\end{document}